\documentclass[twocolumn]{aastex701}

\usepackage{etoolbox}
\journalinfo{}
\makeatletter
\patchcmd{\frontmatter@title@above}
  {{\footnotesize Typeset using \LaTeX\ {\bf twocolumn} style in AASTeX7.0.1}}
  {}{}{\PackageWarning{Vulcanoids}{AASTeX typesetting notice patch failed}}
\makeatother

\usepackage{amsmath}   
\usepackage{graphicx}
\graphicspath{{images/}}

\begin{document}

\title{Searching for Vulcanoids: Observational Constraints and Strategies}



\author[0000-0000-0000-000X]{Gabriele Umbriaco}
\affiliation{Dipartimento di Fisica e Astronomia ``Augusto Righi'', Alma Mater Studiorum -- Universit\`a di Bologna, Italy}
\email{gabriele.umbriaco@unibo.it}

\author{Thimea Armenio}
\affiliation{Dipartimento di Fisica e Astronomia ``Augusto Righi'', Alma Mater Studiorum -- Universit\`a di Bologna, Italy}
    \email{thimea.armenio@gmail.com}

\author{Albino Carbognani}
\affiliation{INAF - Osservatorio di Astrofisica e Scienza dello Spazio, Bologna, Italy}
\email{albino.carbognani@inaf.it}

\author{Silvia Galleti}
\affiliation{INAF - Osservatorio di Astrofisica e Scienza dello Spazio, Bologna, Italy}
\email{silvia.galleti@inaf.it}

\correspondingauthor{Gabriele Umbriaco}

\begin{abstract}
Vulcanoids are hypothetical asteroids on long-lived orbits interior to Mercury's orbit, where collisions and radiative forces may have depleted any primordial population. We review previous ground- and space-based searches and compare their model-dependent limits in a common heliocentric distance--diameter plane, under explicitly stated photometric assumptions. Preliminary observations made during the 12 August 2026 total solar eclipse in Spain reached approximately magnitude $+10$ in a low-altitude field. We then evaluate the prospects for the 2 August 2027 eclipse with a simplified population-yield model. As an optimistic case, we take the STEREO/HI-1 upper limit of 76 objects with diameters between 1 and 5.7 km as the actual population, in a $5^\circ\times4^\circ$ field centered $9^\circ$ from the Sun and for an assumed limiting magnitude $V=14$ (a design target, not yet demonstrated). The mean number of detectable Vulcanoids is 0.1 for a geometric albedo $p_V=0.05$, an 11\% probability of at least one detection. For $p_V=0.20$ it is 1.2 and 71\%, but this is only a sensitivity test and not a forecast. The results assume ideal recovery and a uniform limiting magnitude. They change by tens of percent with the phase law or the size distribution, and by factors of several with the pointing or the population size. The model cannot yet select an optimal pointing, because the real limiting magnitude falls toward the Sun. The 2027 total solar eclipse offers a valuable opportunity to test the model and to improve constraints on this elusive asteroid population.
\end{abstract}


\keywords{Asteroids --- Vulcanoids --- Total Solar Eclipse}

\section{Introduction}
\label{sec:introduction}

The possible existence of a population of asteroids orbiting the Sun within Mercury's orbit remains an open question in planetary science. These hypothetical objects, commonly called \emph{Vulcanoids}, would occupy one of the least explored regions of the Solar System \citep{EvansTabachnik1999, SternDurda2000, BeechPeltier2017}.

The modern search for Vulcanoids has its historical origin in the anomalous advance of Mercury's perihelion. In 1859, Urbain Le Verrier reported a residual perihelion precession of about 43 arcseconds per century that could not be accounted for by the gravitational perturbations of the known planets \citep{LeVerrier1859}. An undiscovered planet or a collection of smaller bodies inside Mercury's orbit was among the proposed explanations, motivating searches for the hypothetical planet Vulcan, particularly during solar eclipses. No reliable detection was confirmed. In 1915, Einstein showed that general relativity accounts for Mercury's anomalous perihelion advance without the need for an additional planet \citep{Einstein1915}. For a more detailed historical review, the reader can consult the master's thesis of one of us \citep{Thimea2026}. Nevertheless, the non-existence of a massive planet does not exclude a population of much smaller bodies on stable intra-Mercurial orbits, as Le Verrier had also hypothesized.

The current Vulcanoid population, if it exists, is probably a small remnant of a hypothetical primordial Vulcanoid population, due to the combined effects of collisional evolution and subsequent radiative transport of collisional fragments. Cosmogonical models suggest that this primordial population could have originated as a natural product of terrestrial planet formation. For instance, the aerodynamic drag in the solar nebula could have caused a density-dependent fractionation of planetesimals, leaving an iron-rich residue in Mercury's zone and at smaller heliocentric distances. Alternatively, as hypothesized by \citet{Wetherill1986} and \citet{Cameron1986} in 1986, if Mercury's high iron-to-silicate ratio is the result of a catastrophic impact that stripped away its primordial silicate mantle, Vulcanoids could be the fragments of proto-Mercury's mantle or debris from other collisions in that region.

The existence of a primordial Vulcanoid population was also proposed as an alternative solution to the paradox of Mercury's cratering chronology~\citep{Leake1987}. Traditionally, the chronology 
of Mercury's craters was assumed to date back to the Late Heavy Bombardment (LHB), a period of intense asteroid impacts that occurred during a narrow interval between 3.92 and 3.85 billion years ago~\citep{taylor2006}. However, this assumption conflicts with the planet's thermal and geophysical models. Mercury has an active global magnetic field, implying that its core is still partially molten~\footnote{If the core had completely solidified over this time, it would have caused a global radial contraction of approximately 17~km. However, the observed lobate scarps on the surface suggest a global contraction of only $1-2~\text{km}$}. Furthermore, if core formation had occurred late in the planet's history, the associated heating and expansion would have erased all previously formed craters. To reconcile these geophysical constraints, \citet{Leake1987} suggest that Mercury's craters might not have been caused by the same impactor populations that bombarded the Moon; instead, they could be the results of a prolonged bombardment by Vulcanoids.

As we can see, the discovery of the Vulcanoids would provide information about the formation and early evolution of planetesimals in the innermost Solar System; conversely, well-characterized non-detections can constrain their present-day abundance and physical properties. Their proximity to the Sun, however, makes Vulcanoids exceptionally difficult to detect, either from the ground or from spacecraft.

In this paper, we briefly review the main dynamics and physical properties of the Vulcanoid region in Section~\ref{sec:dynamics}, and the main search results, both from space and ground, in Section~\ref{sec:searches}. Considering all the major searches made up to today, we compare their limits in a common plane in Section~\ref{sec:detectability_map}. In Section~\ref{sec:pilot2026}, we briefly discuss the observations we have made during the total solar eclipse of August 12, 2026, in Spain, and in Section~\ref{sec:prospects2027}, the prospects for the August 2, 2027, North Africa total solar eclipse. The population-yield model, which is the main new result of this paper, is described in Section~\ref{sec:model} and its results are given in Section~\ref{sec:results}: there we estimate how many Vulcanoids could be observed in a wide field as a function of the limiting magnitude, the pointing and the assumed population. The limitations of the model are collected in Section~\ref{sec:limitations}, and in Section~\ref{sec:conclusions} we provide our conclusions.

The observations of the 2026 eclipse, and the photometric depth reached, are reported in a companion paper \citep{CarbognaniEtAl2027}, which we cite here only for the figures needed in the planning of 2027. The original results of the present paper are the comparison of published limits in a common plane (Section~\ref{sec:detectability_map}) and the yield model with its sensitivity tests (Sections~\ref{sec:model}--\ref{sec:limitations}).

\section{The Vulcanoid Region: Orbital Stability and Physical Evolution}
\label{sec:dynamics}

\subsection{Dynamical stability and viewing geometry}
\label{subsec:stability}

Proximity to the Sun and the presence of the planets Mercury and Venus make survival in an extreme, radiation-rich environment, as well as the orbital dynamics of Vulcanoids, complex. Numerical integrations by \citet{EvansTabachnik1999} identified a region of long-term orbital stability extending approximately from 0.09 to 0.21~au from the Sun for a body of at least 0.1 km in diameter. Beyond 0.21 au, the combined gravitational perturbations from Venus and the highly eccentric orbit of Mercury rapidly destabilize and eject any asteroid from the zone \citep{SternDurda2000}, while at low heliocentric distance, the solar insolation is so intense that even a hypothetical iron body 100 km in diameter would entirely evaporate within the lifetime of the Solar System \citep{StefflEtAl2013}. More detailed calculations revealed a non-uniform structure, including destabilizing mean-motion resonances near 0.15 and 0.18~au, associated with Mercury and Venus \citep{EvansTabachnik2002}. The precise boundaries depend on the orbital elements and on the adopted dynamical and physical survival criteria; therefore, the often-quoted interval of 0.09--0.21~au should be regarded as an approximate description of the putative stable zone rather than a sharp physical boundary.

From Earth, the Vulcanoid region lies at very small angular separations from the Sun. For a body on a circular, coplanar orbit of radius $a$, observed from Earth at a heliocentric distance $r_{\oplus}$, the greatest possible solar elongation is:

\begin{equation}
    \epsilon_{\max}=\arcsin\left(\frac{a}{r_{\oplus}}\right).
    \label{eq:maximum_elongation}
\end{equation}

Taking $r_{\oplus}\simeq 1$~au, the inner and outer edges of the nominal zone correspond to maximum elongations of approximately $5.2^{\circ}$ and $12.1^{\circ}$, respectively. Individual objects may appear much closer to the Sun, depending on their orbital phase and inclination. The combined effect of solar glare, atmospheric scattering, and the small angular separation explains why ordinary twilight searches have limited sensitivity.

\begin{figure}[ht!]
    \centering
    \includegraphics[width=\columnwidth]{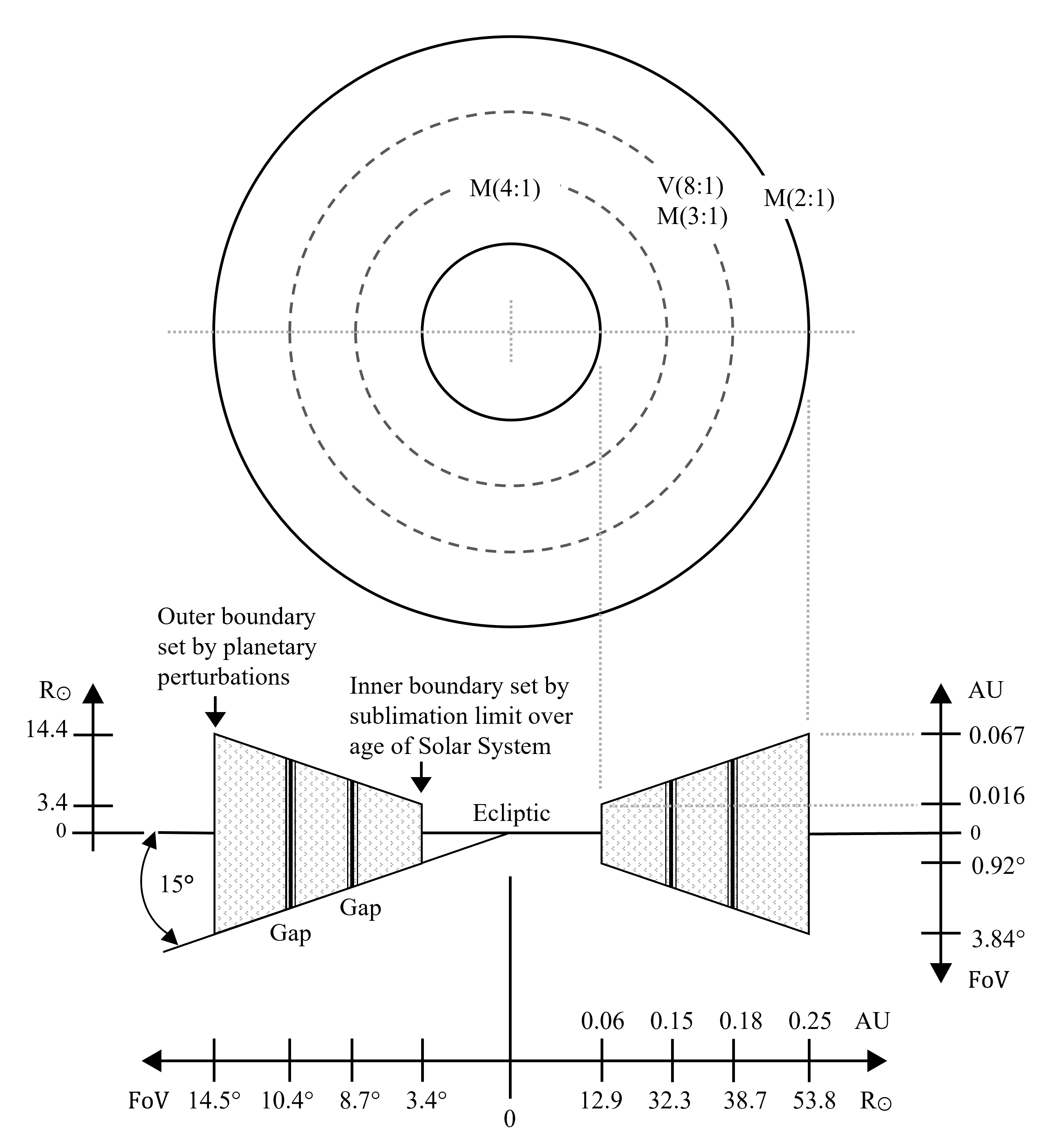}
    \caption{\textbf{Schematic of the maximum Vulcanoid Zone stability regions.} The diagram highlights the inner boundary driven by sublimation, the outer boundary set by planetary perturbations, and the orbital gaps corresponding to mean-motion resonances. Adapted and redesigned from \citet{Peltier2019}.}
    \label{fig:vz_map}
\end{figure}

\subsection{Thermal evolution and radiative transport}
\label{subsec:thermal}

Long-term orbital stability does not by itself guarantee the survival of a solid body. Vulcanoids would experience intense solar irradiation, potentially leading to thermal fracturing, sublimation of susceptible constituents, and surface evolution \citep{BeechPeltier2017}. For a rapidly rotating, approximately isothermal spherical body, an illustrative blackbody equilibrium-temperature estimate is:

\begin{equation}
    T_{\mathrm{eq}}=\left[\frac{(1-A_{\mathrm B})L_{\odot}}{16\pi\varepsilon\sigma r^{2}}\right]^{1/4},
    \label{eq:equilibrium_temperature}
\end{equation}

In Eq.~\ref{eq:equilibrium_temperature}, $A_{\mathrm B}$ is the Bond albedo, $L_{\odot}=3.828 \times 10^{26}~\text{W}$ the Sun's luminosity, $\varepsilon$ the thermal emissivity, $\sigma= 5.670374419 \times 10^{-8} ~\text{W}\cdot\text{m}^{-2}\cdot\text{K}^{-4}$ the Stefan--Boltzmann constant, and $r$ the heliocentric distance. For $A_{\mathrm B}=0.20$, $\varepsilon=0.9$, and $r=0.15$~au, this simplified model gives $T_{\mathrm{eq}}\simeq696$~K. This equilibrium temperature can rise if the Bond albedo is lower, such as 0.05. In this case, the temperature from Eq.~\ref{eq:equilibrium_temperature} rises by about 4\%. Actual surface temperatures depend on rotation, thermal inertia, latitude, and illumination conditions, and can differ substantially from this global equilibrium value, which is useful to estimate the order of magnitude.

Non-gravitational forces, such as Poynting--Robertson and Yarkovsky effects, introduce an additional size-dependent depletion mechanism. The Poynting--Robertson effect is a drag that causes small particles to lose orbital angular momentum and migrate sunward, with a characteristic timescale that increases with particle size and approximately with the square of the orbital distance under standard simplifying assumptions \citep{BurnsLamySoter1979}. For asteroids with a diameter of 50 m at 0.15 au, the decay time is comparable to the current age of the Solar System. In contrast, for bodies of 1 km, it reaches about 32 Gyr, rendering their orbits effectively stable.

The Yarkovsky effect arises from the recoil force due to anisotropic thermal emission from a rotating body. It consists of two components: diurnal and seasonal. The diurnal component is associated with the asteroid’s rotation and, depending on the spin direction, can either increase or decrease the semi-major axis. The seasonal component, instead, is due to the revolution around the Sun and always decreases the orbital radius. For rapidly rotating asteroids, the diurnal component is damped, because the surface temperature varies little over one rotation. The seasonal component, which does not depend on the spin rate, then dominates. In this regime the net Yarkovsky drift is inward and adds to the Poynting--Robertson drag; only a non-negligible diurnal component with prograde spin could work against it. For a 1 km asteroid with a rotation period of 5 h at 0.15 au and an obliquity of $45^\circ$, the decay timescale associated with the seasonal Yarkovsky effect is of the order of 2 Gyr \citep{VokrouhlickyFarinellaBottke2000}.

Collisional evolution is equally important. \citet{SternDurda2000} showed that collisions among putative Vulcanoids would efficiently erode a substantial primordial population unless the orbital eccentricities were extremely small or other favorable physical conditions were in place. Dynamical transport of the resulting fragments can further deplete the region. Taken together, these processes suggest that any extant population could be sparse, but they do not establish that the region is entirely empty. The survival probability is expected to vary with heliocentric distance, and the outer portion of the stable zone is often considered particularly favorable for the survival of larger bodies \citep{EvansTabachnik2002, SternDurda2000}.

\section{Observational Searches and Present Constraints}
\label{sec:searches}

\subsection{Space-based surveys}
\label{subsec:space}
The problem of Vulcanoids' proximity to the Sun can be circumvented by observing from space, particularly using images from the SOHO (Solar and Heliospheric Observatory) space telescope, a joint ESA-NASA project launched in 1995 for continuous observation of our star. The space-based observations avoid the atmospheric scattering and extinction that severely limit ground-based surveys near the Sun.

In 2000, \citet{DurdaEtAl2000} analyzed a continuous 40-day sequence of images (from January 1 to February 9, 1997) from the SOHO/LASCO C3 coronagraph, searching for potential Vulcanoids in heliocentric orbits with radii from $0.07$ to $0.21~\mathrm{au}$. 

The choice of a 40-day observation window was not arbitrary but derives from the fact that the synodic period of a body at the outer edge of the Vulcanoids zone ($0.21~\mathrm{au}$) is 38.87 days. By exceeding this duration, the authors ensured that any Vulcanoid crosses the instrument's field of view at least once.

The search was performed by visually blinking daily image averages that had been registered on background stars to identify any moving objects not present in the catalogs. To test the instrument's sensitivity and the effectiveness of the blinking technique, around 50 artificially simulated Vulcanoids with magnitudes ranging from $V=6.0$ to $9.5$ were inserted into the archival images. The reliability of this method was further confirmed by the incidental detection of well-known moving bodies, including the asteroid 4 Vesta at magnitude 7.7 and the planets Uranus and Neptune.

Within the surveyed region, no positive detections were obtained, establishing a moving-object detection limiting magnitude of $V=8.0$. Based on this photometric limit, and assuming a Mercury-like albedo ($p_V=0.14$), the search ruled out the existence of Vulcanoids larger than $20~\mathrm{km}$ in diameter at the inner boundary and larger than $60~\mathrm{km}$ at the outer boundary \citep{DurdaEtAl2000}. Finally, by extrapolating the results using a collisional-equilibrium power-law size distribution, the authors estimated that the entire Vulcanoid population larger than $1~\mathrm{km}$ in diameter comprises roughly 1,800 to 42,000 objects.

A more sensitive search was performed using archival Heliospheric Imager-1 observations from the Solar TErrestrial RElations Observatory (STEREO) mission. \citet{StefflEtAl2013} obtained a $3\sigma$ constraint against Vulcanoids larger than 5.7~km in diameter within the surveyed orbital parameter space, assuming eccentricities $e\leq0.15$, inclinations $i\leq15^{\circ}$, an \emph{R-band} geometric albedo $p_R=0.05$, and a Mercury-like phase function \citep{StefflEtAl2013}. Under the additional assumption of a collisional-equilibrium differential size distribution with power-law exponent $-3.5$, the same analysis implied an upper limit of 76 objects larger than 1~km. This population estimate is model-dependent and should not be interpreted as a directly observed count.

Complementary searches were performed using the MESSENGER spacecraft near Mercury. Pointing restrictions imposed by solar illumination limited the accessible region, but the spacecraft perspective provided sensitivity to objects that are difficult to observe from Earth. While the mission did not yield any positive discoveries, the spacecraft's close proximity ensured that any potential targets appear significantly brighter than they would from Earth, enabling exceptionally tight constraints. The campaign ruled out the existence of Vulcanoids larger than $4-6.5~\mathrm{km}$ within the surveyed regions \citep{MerlineEtAl2016}.

\subsection{Searches during total solar eclipses}
\label{subsec:eclipse_surveys}

Total solar eclipses offer a different way to reduce the background near the Sun, albeit only for a few minutes. The Moon blocks direct sunlight, allowing wide-field imaging of the circumsolar sky and, potentially, faint moving objects. The background sky brightness during total solar eclipses becomes similar to that about 30 minutes after sunset, and although the sky never becomes completely dark, fainter limiting magnitudes can be reached. The attainable limiting magnitude nevertheless depends on the solar corona, the local atmosphere, the angular distance from the Sun, and the exposure and image-processing strategies.

While early attempts relied on the photographic technology of the time, modern campaigns utilize advanced digital sensors, filters, and image-processing techniques. A particularly relevant and recent campaign was conducted by \citet{ZhaoEtAl2009} during the total solar eclipse of 1~August~2008 in China. Two observing sites, Jiuquan and Yiwu, were used to obtain images of fields near the ecliptic at different times. They equipped a $150~\mathrm{mm}$ aperture telescope, F/1.33, with a Kodak KAF-1001E CCD and a red Schott RG10 filter to attenuate the short-wavelength sky background. No Vulcanoid was identified. The deeper observations at Yiwu reached an approximate limiting magnitude of $V=12.8$ (and $B=13.5$), whereas observations from Jiuquan were substantially shallower. For the albedo assumed by the authors, the null result rules out asteroids larger than $2-6~\mathrm{km}$ in the analyzed area. Clouds, coronal contamination, and incomplete coverage of the Vulcanoid region restricted the conclusions that could be drawn from the null detection \citep{ZhaoEtAl2009}.

These searches illustrate an important distinction between a photometric limiting magnitude and a population-wide size limit. The apparent magnitude of an asteroid depends on its diameter and geometric albedo, as well as on heliocentric distance, observer distance, and phase angle. For a chosen photometric model, it may be written as:

\begin{equation}
    m_V=H_V+5\log_{10}(r\Delta)+\Phi(\alpha),
    \label{eq:apparent_magnitude}
\end{equation}

where $r$ and $\Delta$ are the heliocentric and geocentric distances in au, $\alpha$ is the Sun--object--Earth phase angle, $H_V$ is the absolute magnitude, and $\Phi(\alpha)$ is the phase-angle correction. A conversion from a limiting magnitude to a diameter constraint therefore requires an assumed albedo and an appropriate phase function, together with a description of the surveyed sky coverage and detection completeness \citep{BowellEtAl1989, StefflEtAl2013}. In particular, high phase angles encountered in intra-Mercurial observations make the choice of phase law important, as we see in Section~\ref{sec:results}.

\section{Published Limits in a Common Plane}
\label{sec:detectability_map}

To place the highly heterogeneous historical searches into a coherent physical context, we compared their limits in a common heliocentric distance--diameter ($r$-$D$) plane (Fig.~\ref{fig:detect_map}). To the best of our knowledge, this is the first attempt in the literature to put all major published space- and ground-based constraints in a single plane. We adopted a conservative, ``worst-case'' scenario by scaling all historical limits to a uniform visual geometric albedo of $p_V = 0.05$, representative of dark, primitive C-type carbonaceous bodies \citep{Carbognani2027}, and applying a Mercury-like phase function \citep{veverka1988, DurdaEtAl2000}. A summary of the key parameters and the limits scaled to this scenario is presented in Table~\ref{tab:obs_limits}. Each curve in the figure is a photometric sensitivity limit translated into a diameter. It is not an exclusion of the whole population, because it holds only for the sky region, orbital range and completeness of the search that produced it.

\subsection{How the limits are converted}
\label{subsec:conversion}

\begin{figure*}[ht!]
    \centering
    \includegraphics[width=0.85\textwidth]{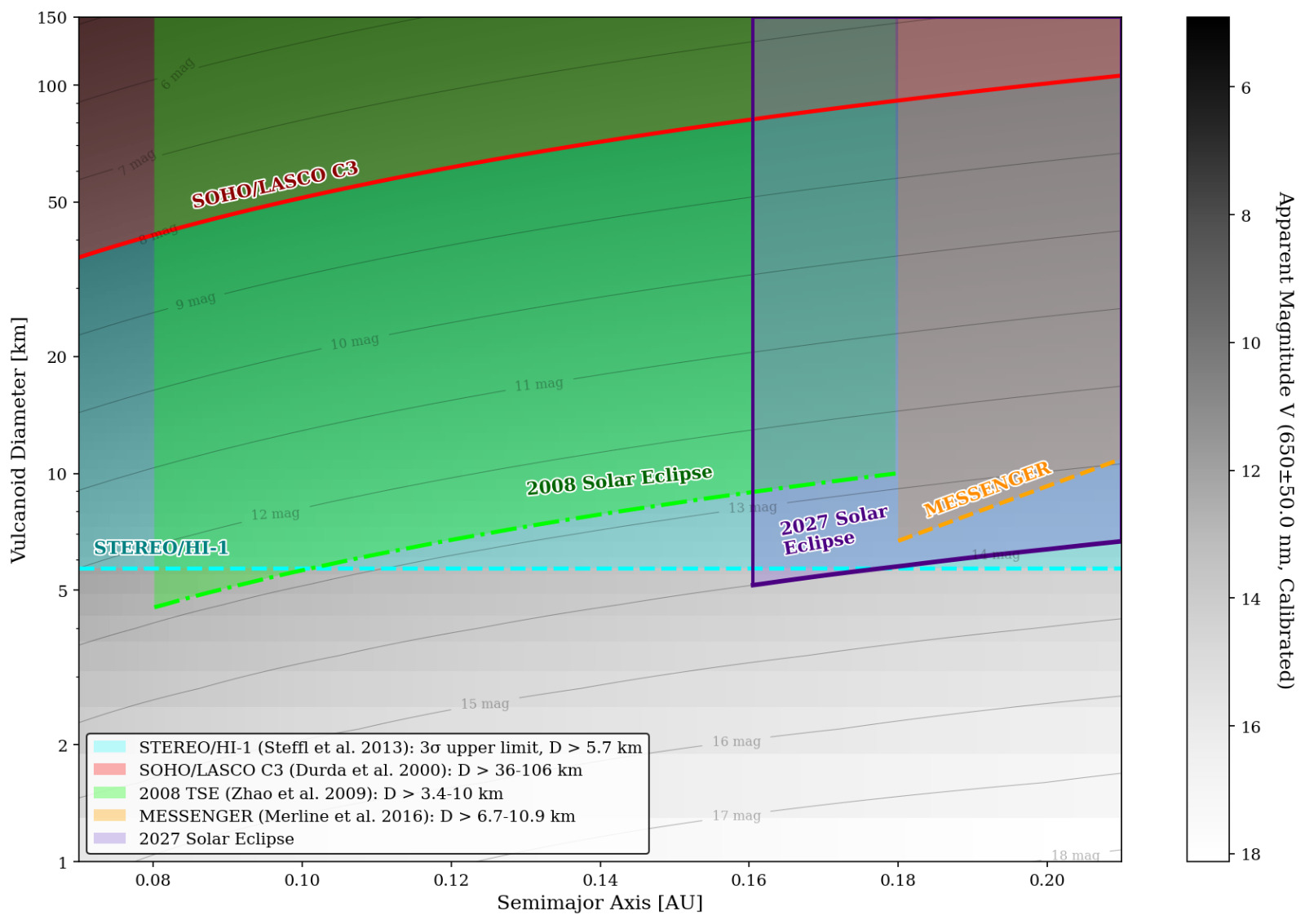}
    \caption{\textbf{Published limits of Vulcanoid searches in a common heliocentric distance--diameter plane.} The background gradient and the black isolines indicate the apparent $V$ magnitude predicted for bodies with a very dark albedo ($p_{V}=0.05$) and a Mercury-like phase function, at a solar phase angle of $90^{\circ}$ (greatest elongation), for circular orbits (semimajor axis equal to heliocentric distance) and $\Delta(r)=\sqrt{1-r^{2}}$~au. The colored areas show the diameters above which each search would have detected an object under these assumptions, and only within the sky region and orbital range covered by that search. They are not exclusions of the whole population. Red curve: SOHO/LASCO C3 ($V<8.0$). Green: 2008 total solar eclipse ($V<12.8$). Cyan: STEREO/HI-1, a $3\sigma$ statistical limit on the population ($D>5.7$~km, $e\leq0.15$, $i\leq15^{\circ}$). Orange: MESSENGER, observing from Mercury's orbit, so its oblique line does not follow the background isolines. Purple: the region targeted by our 2027 eclipse campaign down to $V=13.5$, which is a design target and not an achieved limit.}
    \label{fig:detect_map}
\end{figure*}

For the searches that quote a limiting magnitude (SOHO/LASCO C3 and the 2008 eclipse) the conversion is the same. We take an object at greatest elongation, so that the phase angle is $90^{\circ}$ and $\Delta(r)=\sqrt{1-r^2}$~au (Section~\ref{sec:dynamics}), compute $m_V$ from Eq.~\ref{eq:apparent_magnitude}, with $H_V$ from Eq.~\ref{eq:vulcanoid_magnitude_2027} and the Mercury-like phase function of Eq.~\ref{eq:mercury_phase_function}, and solve for the diameter at which $m_V$ equals the quoted limit. The same relation gives the background isolines of Fig.~\ref{fig:detect_map}. The historical eclipse limits of Perrine and Campbell are taken as quoted, and they are the least certain entries of Table~\ref{tab:obs_limits}. For STEREO/HI-1 we use the diameter limit of \citet{StefflEtAl2013}. For MESSENGER we use the diameters quoted by \citet{MerlineEtAl2016}, rescaled to $p_V=0.05$.

Three differences between the sources are not corrected, and they are a systematic uncertainty of the map. First, the bandpasses differ: \citet{ZhaoEtAl2009} used a red filter and quote $V$, while the STEREO limit was derived for the $R$ band with $p_R=0.05$. We take $p_R=p_V$, which is equivalent to a body with the colors of the Sun, and we neglect any spectral slope. Second, the phase function is the same for all searches, even if the original authors may have used a different one. Third, the detection efficiencies of the original pipelines (trailing losses, sky coverage, completeness) are not modeled. Changing the albedo alone does not remove these differences.

On the horizontal axis we plot the semimajor axis $a$, and in the text we use the heliocentric distance $r$. The two are the same only for circular orbits, which is the assumption behind Eq.~\ref{eq:maximum_elongation} and behind $\Delta(r)$. For eccentric orbits $r$ changes along the orbit and the one-to-one relation between a point of the plane and a brightness is lost. The STEREO limit explicitly assumes $e\leq0.15$.

\begin{table*}[ht!]
    \centering
    \caption{\textbf{Summary of the most significant historical Vulcanoid searches.} Original physical diameter limits have been scaled to represent a uniform worst-case scenario ($p_V = 0.05$, Mercury-like phase function). Asterisks (*) denote physical limits that vary dynamically depending on the heliocentric distance within the surveyed region.}
    \label{tab:obs_limits}
    \resizebox{0.97\textwidth}{!}{\hspace*{-42.6pt}\begin{tabular}{lclcc}
        \hline\hline
        Survey & Year & Platform & Lim. Mag. ($V$) & $D$ (km) \\
        \hline
        Perrine \& Campbell \citep{perrine1902results, campbell1909reports} & 1901--1909 & Ground (Eclipse) & $8.0 - 9.0$ & $> 48$ \\
        SOHO/LASCO C3 \citep{DurdaEtAl2000} & 2000 & Space & $8.0$ & $36 - 106$* \\
        \citet{ZhaoEtAl2009} & 2008 & Ground (Eclipse) & $12.8$ & $3.4 - 10$* \\
        STEREO/HI-1 \citep{StefflEtAl2013} & 2013 & Space & $13.0$\textsuperscript{\dag} & $5.7$ \\
        MESSENGER \citep{MerlineEtAl2016} & 2016 & Space (Mercury orbit) & $8.0$ & $6.7 - 10.9$* \\
        \hline
    \end{tabular}}
    \par\smallskip
    \parbox{0.9\textwidth}{\footnotesize\textsuperscript{\dag} For STEREO/HI-1, the value of 13.0 represents the nominal instrumental limiting magnitude for a point source in the HI-1 field of view. The search established a uniform physical diameter limit of $5.7$~km across the entire Vulcanoid Zone, based on the detection-efficiency models of \citet{StefflEtAl2013}.}
\end{table*}

Because Vulcanoids are close to the Sun, they are conventionally targeted near their maximum solar elongation from Earth; see Eq.~\ref{eq:maximum_elongation}. In this optimal viewing geometry, the Sun, the asteroid, and the Earth form a right-angled triangle, meaning that the geocentric distance $\Delta$ of the object is not a fixed parameter but scales dynamically as a geometric function of its heliocentric distance $r$, expressed as $\Delta(r) = \sqrt{1 - r^2}$~au. This geometric coupling is fundamental to interpreting the distinct shapes of the limits shown in Figure~\ref{fig:detect_map}, which summarizes the previously discussed observational constraints.

The shape of each limit in Figure~\ref{fig:detect_map} directly reflects its specific detection methodology and the observer location. The boundaries established by SOHO/LASCO C3 ($V = 8.0$, corresponding to physical diameters of $36-106$~km) \citep{DurdaEtAl2000} and the 2008 total solar eclipse campaign by \citet{ZhaoEtAl2009} ($V = 12.8$, equivalent to bodies of $3.4-10$~km) follow characteristic curved paths. Since the apparent magnitude depends on both diameter and heliocentric distance, bodies of different sizes may exhibit the same apparent brightness if located at different distances from the Sun. Because these surveys were limited by a fixed apparent visual magnitude, the physical diameter of a detectable body must increase as it moves farther from the Sun or Earth to maintain the same apparent brightness, thereby generating the curved magnitude isolines in the background. Conversely, the constraint from STEREO/HI-1 is represented by a flat horizontal line at $D = 5.7$~km across the entire Vulcanoid Zone. As demonstrated by \citet{StefflEtAl2013}, the severe trailing loss and extreme phase-angle fluctuations of fast-moving Vulcanoids dynamically degrade the Signal-to-Noise Ratio (SNR), preventing the application of a uniform magnitude limit. Their randomized synthetic-injection pipeline instead established a direct physical diameter threshold independent of heliocentric distance. Decoupled from Earth-based geometry, the limit of the MESSENGER orbital search forms a steep, oblique line between $6.7$ and $10.9$~km \citep{MerlineEtAl2016}. Because MESSENGER operated directly from Mercury’s orbit, its target-to-observer distance was completely independent of the Earth-centric $\Delta(r)$ relation; furthermore, thermal safety constraints prohibited the spacecraft from pointing within $30^\circ$ of the Sun, restricting its search only to the outer portion of the Vulcanoid Zone between $0.18$ and $0.21$~au \citep{MerlineEtAl2016}.

Note also that only the STEREO curve is a statistical constraint on the population within a stated orbital range. The other curves are photometric sensitivities in a limited area of the sky, and their coverage and completeness are not folded in.

Objects lying outside these colored regions are not constrained by the published searches, under the assumptions above, and are therefore the primary targets of future observational campaigns. Specifically, the comparison shows a gap in the $1\text{ to }5.7$~km range. Below the $5.7$~km limit established by STEREO and above the $1$~km lower physical limit, where Poynting-Robertson drag and thermal erosion would rapidly clear smaller bodies over the age of the Solar System, the population of Vulcanoids is largely unconstrained.


\section{Preliminary Observations during the 12 August 2026 Total Solar Eclipse}
\label{sec:pilot2026}

The total solar eclipse of 12~August~2026 offered an opportunity to assess the practical difficulties of observing the Vulcanoid region from the ground. A preliminary campaign was conducted near Burgos, Spain, where the Sun was at a very low altitude during totality. The primary goal was to evaluate the achievable image depth and the influence of observing conditions rather than to claim a population-wide detection limit.

Two complementary imaging systems were used to monitor fields near the ecliptic, about $10^{\circ}$ from the Sun. One employed a fast 135-mm telephoto lens (F/2) with a monochrome CMOS detector and a minus-violet filter (field of view of $5.84^\circ \times 3.90^\circ$); the other used a larger-aperture, fast optical system, i.e., a Baker-Schmidt 200-mm F/2.2, with a separate full-frame CMOS camera (field of view is $4.68^\circ \times 3.12^\circ$).

According to the preliminary analysis of the observations, stacking the wide-field images revealed stars down to an apparent magnitude of approximately $+10$ in the eastern Vulcanoid Zone, despite the observed field being only about $11^{\circ}$ above the horizon. The observations demonstrate the challenges posed by low-altitude eclipse conditions and provide a practical basis for setting, as a design target, a limiting magnitude between +13 and +14 for the Baker-Schmidt instrument under the more favorable geometric conditions of the North Africa eclipse of August 2, 2027. This depth has not been demonstrated yet. The detailed results of the Spanish observations, including the photometric calibration, are presented in a separate paper \citep{CarbognaniEtAl2027}.

\section{Prospects for the 2 August 2027 Total Solar Eclipse}
\label{sec:prospects2027}

The total solar eclipse of 2~August~2027 will cross southern Europe, North Africa, and parts of the Middle East, with maximum totality lasting approximately 6~min~23~s \citep{NASA2027Eclipse}. Compared with the 2026 campaign in northern Spain, several sites along the 2027 path will offer a considerably higher solar altitude during totality. This is favorable because shorter atmospheric paths can reduce extinction and scattered light, although local aerosol conditions and proximity to the corona will continue to determine the actual sky background.

The observational strategy must balance two competing requirements. High sensitivity to faint point-like sources favors good image quality, suitable sampling, and low background, whereas the projected Vulcanoid region spans several degrees and thus requires a comparatively wide field of view. For a fixed detector format, increasing the focal length reduces the available angular field of view; consequently, an effective search must optimize the optical configuration for both angular coverage and the limiting magnitude, rather than maximize either one independently.

The limiting magnitudes of $V\sim13$--14 can be considered useful \emph{design targets} for deeper eclipse observations, rather than demonstrating the capabilities of the proposed system or guaranteeing sensitivity to all kilometer-sized Vulcanoids. Reaching such depths depends on detector throughput, sky surface brightness, atmospheric extinction, point-spread-function width, and the total number of usable frames. Because a Vulcanoid changes apparent position during the observing sequence, co-adding images in the sidereal frame alone can reduce its signal. A track-and-stack search across physically plausible angular-velocity vectors can instead preserve the flux of a moving target, although this requires a carefully quantified assessment of false-positive rate and completeness.

A promising approach is to establish two observing stations at separated locations along the path of totality, and for this purpose we have selected the localities of Bawiti and south of Marsa Alam in Egypt, with a temporal distance of about 20 minutes. Their observations can be timed to image overlapping celestial fields and help identify genuine moving sources. Expected apparent motions are of the order of several arcseconds per minute for representative intra-Mercurial geometries, but can vary substantially with the orbit and viewing configuration. Cross-site matching can reduce instrumental false positives and provide additional astrometric information; however, a short observed arc does not by itself determine a unique heliocentric orbit or conclusively distinguish a Vulcanoid from every other Solar System object. Known-object ephemerides, precise timestamps, astrometric calibration, and additional observations whenever possible will be essential.

\section{Population-Yield Model}
\label{sec:model}

An assessment of the scientific return of the 2 August 2027 eclipse must consider not only the instrumental limiting magnitude, but also the number of potential Vulcanoids projected into the observed field and their apparent brightness. We therefore developed a simplified population-yield model that estimates the expected number of objects brighter than a prescribed limiting magnitude within a rectangular field of view (FoV). The calculation is intended as an illustrative, population-dependent prediction rather than a calibrated survey-completeness estimate.

\subsection{Population and orbits}
\label{subsec:population}

We adopt the conditional upper limit of 76 Vulcanoids with diameters $D\geq1\,\mathrm{km}$ derived by \citet{StefflEtAl2013} from the non-detection in the STEREO/HI-1 data, assuming a differential collisional-equilibrium size distribution with slope $-3.5$ \citep{Harris2021}. This value is \emph{not} a measured population: for the present calculation we assume, as an optimistic limiting case, that the actual number is exactly $N_{\mathrm{V}}=76$. The differential power-law distribution is:

\begin{equation}
    \frac{\mathrm{d}N}{\mathrm{d}D}=C D^{-q},\qquad q=3.5,
    \label{eq:vulcanoid_size_distribution_2027}
\end{equation}

with $1\leq D\leq5.7\,\mathrm{km}$ because we assume that no Vulcanoids larger than this diameter value exist. The upper diameter cutoff is an idealized implementation of the $3\sigma$ limit reported by \citet{StefflEtAl2013}; that observational limit is conditional on $e\leq0.15$, $i\leq15^{\circ}$, an $R$-band geometric albedo $p_R=0.05$, and a Mercury-like phase function \citep{StefflEtAl2013}. Truncating and renormalizing the size distribution to contain 76 bodies is a deliberately simplified scenario, not a statistically unique inference from the STEREO observations.

We have assumed circular heliocentric orbits, with semimajor axes distributed uniformly over $0.09\leq a\leq0.21\,\mathrm{au}$, consistent with the approximate extent of the dynamically stable region as discussed in Section~\ref{sec:dynamics}. The inclinations are drawn from a Gaussian distribution with standard deviation $5^{\circ}$, truncated at $i=15^{\circ}$; longitudes of ascending node and orbital phases are uniformly distributed. These choices provide a reproducible illustrative population, rather than a model of the actual dynamical occupation of individual stability islands. Earth's heliocentric distance is fixed at $1\,\mathrm{au}$, and all positions are evaluated at one representative epoch in a Sun-centered ecliptic coordinate system.

\subsection{Photometry}
\label{subsec:photometry}

We adopt a uniform visual geometric albedo $p_V=0.05$ and compute for each object of diameter $D$ (in km) the absolute magnitude using \citep{Harris2002}:

\begin{equation}
    H_V(D)=5\log_{10}\!\left(\frac{1329}{D\sqrt{p_V}}\right)
    \label{eq:vulcanoid_magnitude_2027}
\end{equation}

and the apparent magnitude $V$ is computed with Eq.~\ref{eq:apparent_magnitude}. For the baseline prediction, $\Phi_V(\alpha)$ is calculated from the empirical Mercury $V$-band phase polynomial of \citet{MallamaHilton2018}, normalized to a zero-phase correction, with $\alpha$ in degrees:

\begin{equation}
\begin{aligned}
\Phi_V(\alpha) ={}&
  6.3280 \times 10^{-2}\alpha
 -1.6336 \times 10^{-3}\alpha^2 \\
&+3.3644 \times 10^{-5}\alpha^3
 -3.4265 \times 10^{-7}\alpha^4 \\
&+1.6893 \times 10^{-9}\alpha^5
 -3.0334 \times 10^{-12}\alpha^6
\end{aligned}
\label{eq:mercury_phase_function}
\end{equation}

The original sixth-order polynomial was normalized by subtracting its constant term, -0.613, corresponding to Mercury's magnitude at unit heliocentric and geocentric distances and zero phase angle. This constant must not be included in our Vulcanoid phase correction, because the absolute magnitude $H_V$ in Eq.~\ref{eq:apparent_magnitude} already accounts for the Vulcanoid's intrinsic brightness, so that $\Phi_V(0)=0$. This provides an empirical approximation to the phase-dependent brightness variation of hypothetical Vulcanoids, although their actual surface scattering properties remain unknown. The use of $p_V=0.05$ in Eq.~\ref{eq:vulcanoid_magnitude_2027} likewise differs explicitly from the $R$-band albedo assumption in the STEREO analysis.

\subsection{Expected yield and detection probability}
\label{subsec:yield}

For each orbital geometry $j$ (i.e., fixed $r$, $\Delta$ and $\alpha$), let $m_{1,j}$ denote the apparent magnitude of a hypothetical $1\,\mathrm{km}$ object. Reversing Eq.~\ref{eq:vulcanoid_magnitude_2027} to obtain the asteroid diameter and using Eq.~\ref{eq:apparent_magnitude} to eliminate the absolute magnitude, the minimum diameter satisfying an assumed magnitude limit $V_{\mathrm{lim}}$ is:

\begin{equation}
    D_{\mathrm{lim},j}=1\,\mathrm{km}\;10^{(m_{1,j}-V_{\mathrm{lim}})/5}.
    \label{eq:vulcanoid_limiting_diameter_2027}
\end{equation}

The fraction of the truncated population brighter than that limit is found analytically by integrating Equation~\eqref{eq:vulcanoid_size_distribution_2027}:

\begin{equation}
 f_D(D_{\mathrm{lim}})=
 \begin{cases}
 1, & D_{\mathrm{lim}}\leq D_{\min},\\[2pt]
 \displaystyle\frac{D_{\mathrm{lim}}^{\,1-q}-D_{\max}^{\,1-q}}
 {D_{\min}^{\,1-q}-D_{\max}^{\,1-q}}, & D_{\min}<D_{\mathrm{lim}}<D_{\max},\\[7pt]
 0, & D_{\mathrm{lim}}\geq D_{\max},
 \end{cases}
 \label{eq:vulcanoid_bright_fraction_2027}
\end{equation}

where $D_{\min}=1\,\mathrm{km}$ and $D_{\max}=5.7\,\mathrm{km}$.

The expected Vulcanoids number is evaluated by numerical integration over $J=1.5\times10^6$ randomly generated orbital geometries, while integrating the diameter distribution analytically. Thus, the integration sample does not represent $1.5\times10^6$ real bodies. If $I_{\mathrm{FoV},j}$ equals unity when an object falls inside the rectangular survey field and zero otherwise, the expected number of recoverable Vulcanoids is:

\begin{equation}
 \lambda(V_{\mathrm{lim}})=N_{\mathrm V}\,p_{\mathrm{det}}
=\frac{N_{\mathrm{V}}}{J} \sum_{j=1}^{J} I_{\mathrm{FoV},j}\, f_D(D_{\mathrm{lim},j})\,\eta_j,
 \label{eq:vulcanoid_expected_yield_2027}
\end{equation}

where $p_{\mathrm{det}}$ is the average probability of detecting one randomly selected Vulcanoid and $\eta_j$ represents the recovery efficiency. For the baseline calculation, we set $\eta_j=1$ for all objects satisfying the geometric and photometric criteria.

If the probability of detecting one Vulcanoid is $p_{\mathrm{det}}$, the probability of not detecting it is:

\begin{equation}
P(N_{\mathrm{det}}=0)=1-p_{\mathrm{det}}
\end{equation}

Now consider our population of 76 independently distributed Vulcanoids. The probability of detecting none of them is the product of the individual non-detection probabilities:

\begin{equation}
P(N_{\mathrm{det}}=0)=(1-p_{\mathrm{det}})^{N_{\mathrm V}}
\label{eq:non_detection}
\end{equation}

Substituting the relation $p_{\mathrm{det}}=\lambda(V_{\mathrm{lim}})/N_{\mathrm V}$ from Eq.~\ref{eq:vulcanoid_expected_yield_2027} in Eq.~\ref{eq:non_detection}, we obtain:

\begin{equation}
P(N_{\mathrm{det}}=0)=\left(1-\frac{\lambda(V_{\mathrm{lim}})}{N_{\mathrm V}}\right)^{N_{\mathrm V}}
\label{eq:non_detection2}
\end{equation}

With $N_{\mathrm{V}}$ independently distributed objects, the probability of recovering at least one is the complement of Eq.~\ref{eq:non_detection2}, so:

\begin{equation}
 P(N_{\mathrm{det}}\geq1)=
 1-\left[1-\frac{\lambda(V_{\mathrm{lim}})}{N_{\mathrm{V}}}\right]^{N_{\mathrm{V}}}.
 \label{eq:vulcanoid_at_least_one_2027}
\end{equation}

\subsection{Numerical uncertainty and code}
\label{subsec:numerics}

The Monte Carlo error on $\lambda$, estimated from the sample variance, is below 0.3\% of $\lambda$ for every entry of Tables~\ref{tab:vulcanoid_expected_yield_2027}--\ref{tab:pointing}, and independent runs with different random seeds agree to within 1\%. The numerical uncertainty is therefore negligible compared with the effect of the model assumptions discussed in Section~\ref{sec:results}. The sensitivity tests were computed with an independent implementation of the same model, which reproduces the baseline numbers of Table~\ref{tab:vulcanoid_expected_yield_2027} within the Monte Carlo error. The code is available as described in the Code Availability statement.

\section{Results}
\label{sec:results}

\subsection{Baseline case}
\label{subsec:baseline}

As an illustrative optical configuration, we consider a $5^{\circ}\times4^{\circ}$ field centered $9^{\circ}$ east of the Sun along the ecliptic, with a central ecliptic latitude of $0^{\circ}$. The model predicts that $18\%$ of the assumed population, corresponding to $14$ objects on average, lies geometrically inside this field, regardless of apparent magnitude. The results for three assumed limiting magnitudes are summarized in Table~\ref{tab:vulcanoid_expected_yield_2027} with two geometric albedo values, $p_V=0.05$ (upper block) and $p_V=0.20$ (lower block).

\begin{table}[ht!]
\centering
\caption{Illustrative expected number of Vulcanoids brighter than the assumed limiting magnitude in a $5^{\circ}\times4^{\circ}$ FoV centered $9^{\circ}$ east of the Sun. The population contains 76 bodies with $1\leq D\leq5.7\,\mathrm{km}$, with $p_V=0.05$ (upper block) and $p_V=0.20$ (lower block) and ideal ($100\%$) recovery efficiency. The lower block is a sensitivity test (see text). These are model expectations, not measured detections.}
\label{tab:vulcanoid_expected_yield_2027}
\hspace*{-30.8pt}\begin{tabular}{ccc}
\hline\hline
$V_{\mathrm{lim}}$ (mag) & $\lambda$ (objects) & $P(N_{\mathrm{det}}\geq1)$ \\
\hline
\multicolumn{3}{c}{$p_V=0.05$} \\
\hline
13.0 & 0.002 & $0.2\%$ \\
13.5 & 0.03 & $3\%$ \\
14.0 & 0.1 & $11\%$ \\
\hline
\multicolumn{3}{c}{$p_V=0.20$} \\
\hline
13.0 & 0.3 & $25\%$ \\
13.5 & 0.6 & $46\%$ \\
14.0 & 1.2 & $71\%$ \\
\hline
\end{tabular}
\end{table}

Even in this maximally populated scenario, the mean number of potentially detectable objects remains below unity if they are as dark as C-type asteroids \citep{Carbognani2027}. In particular, an assumed limit of $V=14.0$ gives $\lambda\simeq0.1$ and a probability of at least one detection of approximately $11\%$; conversely, a null result would still have a probability of about $89\%$. A smaller actual population or a recovery efficiency below unity would further reduce these probabilities.

The $71\%$ obtained for $p_V=0.20$ is a sensitivity test, not a forecast. It keeps the 76 objects while the albedo is raised to the value of S-type asteroids \citep{Carbognani2027}. The STEREO limit that gives 76 was derived for $p_R=0.05$ and was not recomputed for brighter surfaces: with a higher albedo the same data would allow fewer objects, and the 71\% would go down. It shows how much the detection chance depends on reflectivity, and nothing more.

\subsection{Sensitivity to the model assumptions}
\label{subsec:sensitivity}

Table~\ref{tab:sensitivity} shows how the baseline changes when one assumption at a time is varied, for $V_{\mathrm{lim}}=14$. If, instead of the empirical Mercury $V$-band phase, we use the simple $H-G$ phase-mag curve defined by \citet{BowellEtAl1989} with the standard value $G=0.15$, $\lambda$ is lower by about 44\% for $p_V=0.05$ and 30\% for $p_V=0.20$. A shallower size distribution ($q=3$) raises $\lambda$ by 74\% and 41\% for the two albedos, and a steeper one ($q=4$) lowers it by 44\% and 29\%. These changes are made at fixed $N_{\mathrm V}=76$, which is not consistent with the STEREO limit itself, since that limit depends on the assumed slope. The inclination dispersion has little effect (less than 3\% between $2^{\circ}$ and $10^{\circ}$), as expected for a field centered on the ecliptic. The yield is higher if the population is concentrated in the outer half of the stable zone ($0.15\leq a\leq0.21$~au, $+13\%$ and $+23\%$) and lower if it is in the inner half. The detection probability scales steeply with the number of bodies: for $N_{\mathrm V}=25$ and 10 the probability at $V_{\mathrm{lim}}=14$ falls to 3.6\% and 1.5\% for $p_V=0.05$, and to 33\% and 15\% for $p_V=0.20$. Finally, a larger field helps: $6^{\circ}\times4^{\circ}$ raises $\lambda$ by 33--45\% and $4^{\circ}\times3^{\circ}$ lowers it by 28--34\%.

\begin{table*}[ht!]
\centering
\caption{Sensitivity of the baseline yield at $V_{\mathrm{lim}}=14$ to one change at a time. The baseline is a $5^{\circ}\times4^{\circ}$ field centered $9^{\circ}$ east of the Sun, $N_{\mathrm V}=76$, $q=3.5$, $\sigma_i=5^{\circ}$, $0.09\leq a\leq0.21$~au and the Mercury-like phase function. $N_{\mathrm{FoV}}$ is the mean number of objects inside the field, whatever their brightness. The Monte Carlo error is below 0.3\% of $\lambda$.}
\label{tab:sensitivity}
\hspace*{-55.9pt}\begin{tabular}{lcccccc}
\hline\hline
 & & \multicolumn{2}{c}{$p_V=0.05$} & & \multicolumn{2}{c}{$p_V=0.20$} \\
\cline{3-4}\cline{6-7}
Variation & $N_{\mathrm{FoV}}$ & $\lambda$ & $P(N_{\mathrm{det}}\geq1)$ & & $\lambda$ & $P(N_{\mathrm{det}}\geq1)$ \\
\hline
Baseline & 13.8 & 0.111 & 10.5\% & & 1.22 & 70.9\% \\
$H-G$ phase law, $G=0.15$ & 13.8 & 0.062 & 6.0\% & & 0.85 & 57.7\% \\
$q=3.0$ & 13.8 & 0.194 & 17.7\% & & 1.72 & 82.4\% \\
$q=4.0$ & 13.8 & 0.062 & 6.0\% & & 0.86 & 58.1\% \\
$\sigma_i=2^{\circ}$ & 13.9 & 0.112 & 10.6\% & & 1.23 & 71.0\% \\
$\sigma_i=10^{\circ}$ & 13.3 & 0.109 & 10.3\% & & 1.19 & 70.0\% \\
$0.15\leq a\leq0.21$~au & 20.2 & 0.125 & 11.8\% & & 1.50 & 78.0\% \\
$0.09\leq a\leq0.15$~au & 7.4 & 0.097 & 9.3\% & & 0.94 & 61.3\% \\
$N_{\mathrm V}=25$ & 4.5 & 0.037 & 3.6\% & & 0.40 & 33.4\% \\
$N_{\mathrm V}=10$ & 1.8 & 0.015 & 1.5\% & & 0.16 & 15.0\% \\
Field $6^{\circ}\times4^{\circ}$ & 16.4 & 0.162 & 15.0\% & & 1.62 & 80.6\% \\
Field $4^{\circ}\times3^{\circ}$ & 10.8 & 0.074 & 7.1\% & & 0.89 & 59.0\% \\
\hline
\end{tabular}
\end{table*}

\subsection{Choice of the pointing}
\label{subsec:pointing}

Table~\ref{tab:pointing} compares the baseline field with alternative pointings. With a constant limiting magnitude, the model favors fields closer to the Sun: moving the center from $9^{\circ}$ to $5^{\circ}$ raises $\lambda$ from 0.11 to 0.85 for $p_V=0.05$, and from 1.2 to 5.3 for $p_V=0.20$. Farther out, the yield drops quickly, and at $13^{\circ}$ the field is almost empty, because the greatest elongation of the outer edge of the stable zone is $12.1^{\circ}$. An offset of $2^{\circ}$ in ecliptic latitude halves the yield, so the field has to be centered on the ecliptic.

\begin{table}[ht!]
\centering
\caption{Expected yield at $V_{\mathrm{lim}}=14$ for a $5^{\circ}\times4^{\circ}$ field at different pointings, with the same population as in Table~\ref{tab:vulcanoid_expected_yield_2027}. The center is given in elongation east of the Sun and, for the last row, with an offset in ecliptic latitude. The limiting magnitude is assumed to be the same in all fields.}
\label{tab:pointing}
\begin{tabular}{lccccc}
\hline\hline
 & & \multicolumn{2}{c}{$p_V=0.05$} & \multicolumn{2}{c}{$p_V=0.20$} \\
Center & $N_{\mathrm{FoV}}$ & $\lambda$ & $P$ & $\lambda$ & $P$ \\
\hline
$5^{\circ}$ & 20.0 & 0.85 & 57\% & 5.3 & 99.6\% \\
$7^{\circ}$ & 19.3 & 0.42 & 34\% & 3.2 & 96\% \\
$9^{\circ}$ & 13.8 & 0.11 & 10.5\% & 1.2 & 71\% \\
$11^{\circ}$ & 6.9 & 0.018 & 1.8\% & 0.38 & 32\% \\
$13^{\circ}$ & 1.9 & $<0.001$ & $<0.1\%$ & 0.07 & 6.9\% \\
$9^{\circ}$, $b=2^{\circ}$ & 6.9 & 0.056 & 5.4\% & 0.61 & 46\% \\
\hline
\end{tabular}
\end{table}

This result does not mean that a field at $5^{\circ}$ is the best choice. The sky brightness near the Sun rises steeply and the real limiting magnitude of the images falls with decreasing elongation, while the model uses the same $V_{\mathrm{lim}}$ everywhere. For this reason the model, in its present form, cannot pick an optimal pointing. The $9^{\circ}$ field of the baseline should be read as an example, not as the optimum of the model. To support a pointing strategy, the yield has to be recomputed with a limiting magnitude that depends on elongation, measured in the 2026 images \citep{CarbognaniEtAl2027}, and with the ephemeris of the actual eclipse.

\section{Limitations of the Model}
\label{sec:limitations}

The model deliberately assumes that the limiting magnitude is spatially constant across the FoV, although the sky background, coronal contribution, and atmospheric extinction depend on angular separation from the Sun. It also neglects the actual 2027 ephemeris, detection losses associated with apparent motion and image stacking, and any non-uniform recovery efficiency. The assumed $V$-band sensitivity also cannot be transferred directly to a different instrumental passband without a throughput and color correction. Orbits are circular and the objects are independent, and a single albedo is used for the whole population. The population itself, 76 objects, is the upper limit of \citet{StefflEtAl2013} under specific assumptions and not a measurement. These approximations are explicit limitations of the present estimate. The predictions, therefore, quantify the potential yield under idealized assumptions and do not, by themselves, establish a new exclusion limit on the Vulcanoid population. Nevertheless, they show that achieving a limiting magnitude of $V\simeq14$ could provide a meaningful chance of detecting a Vulcanoid if a population close to the \citet{StefflEtAl2013} upper limit exists and if its albedo is not very low. For dark bodies, the chance is about 11\% in the baseline field, and it can change by a factor of a few with the assumptions of Section~\ref{sec:results}.

\section{Conclusions}
\label{sec:conclusions}

The possible existence of Vulcanoids remains an open question despite decades of theoretical investigations and observational searches. Dynamical studies identify long-lived orbits interior to Mercury, whereas collisional evolution, thermal processes, and non-gravitational forces could have severely depleted a primordial population \citep{EvansTabachnik1999, SternDurda2000, VokrouhlickyFarinellaBottke2000}. Space-based surveys have imposed stringent, explicitly model-dependent constraints, but have not established that every possible smaller Vulcanoid is absent \citep{DurdaEtAl2000, StefflEtAl2013}.

Our comparison brings together the principal historical limits in a common heliocentric distance--diameter plane. It also emphasizes that the published limits depend on orbital coverage, photometric assumptions, and detection completeness, and cannot be interpreted as unconditional boundaries for every possible Vulcanoid. Only the STEREO result is a statistical constraint on the population; the other curves are photometric sensitivities in limited areas of the sky.

The preliminary campaign conducted during the 12 August 2026 total solar eclipse in Spain illustrates the observational difficulties encountered at low solar altitude: stars down to approximately magnitude $+10$ were identified in the eastern Vulcanoid Zone after image stacking \citep{CarbognaniEtAl2027}. The very long 2 August 2027 total solar eclipse offers more favorable observing geometry at selected North African sites, motivating wider and deeper surveys. Nevertheless, limiting magnitudes of $V=13$--14 remain design targets for the planned observations, not demonstrated performance.

Our population-yield model quantifies how strongly the prospects for detection depend on surface reflectivity. Assuming an illustrative population of $N_{\mathrm V}=76$ Vulcanoids with $1\leq D\leq5.7$~km, a $5^\circ\times4^\circ$ field centered $9^\circ$ east of the Sun contains approximately 14 objects on average, irrespective of brightness. At $V_{\mathrm{lim}}=14$, the expected number brighter than the limiting magnitude is $\lambda\simeq0.1$ for $p_V=0.05$, giving an 11\% probability of detecting at least one object. Thus, a null result would be entirely plausible for a dark population even in this optimistic normalization. The sensitivity tests show that the result also depends on the phase law, the size distribution, the radial distribution of the population and, above all, on the pointing and on the number of bodies.

These estimates must be interpreted as conditional sensitivity tests, not predictions of the actual number of Vulcanoids. The value of 76 is an upper limit inferred by \citet{StefflEtAl2013} under specific $R$-band albedo, orbital, and size-distribution assumptions, not an observed population count, and the 71\% for $p_V=0.20$ (Section~\ref{subsec:baseline}) has to be read in that light. The model also assumes circular orbits, a spatially uniform limiting magnitude, and perfect recovery of objects satisfying the magnitude criterion, so it cannot yet select an optimal pointing.

The 2027 eclipse nevertheless offers a valuable opportunity to test these predictions and to improve constraints on this elusive asteroid population.

\section*{Data Availability}
The data underlying this paper will be shared on reasonable request to the corresponding author.

\section*{Code Availability}
The population-yield code, with the settings used for all tables, is available at [repository and DOI to be added].

\begin{acknowledgments}
This research received no external funding. The authors would like to express their profound gratitude to the INAF - Osservatorio di Astrofisica e Scienza dello Spazio di Bologna (OAS) and the Department of Physics and Astronomy ``Augusto Righi'' of the Alma Mater Studiorum - Universit\`a di Bologna for their fundamental support. We also thank the Department of Physics and Astronomy of the Universit\`a di Padova, the Loiano Astronomical Station, and INAF-OAS for providing several of the instruments utilized during the August 12, 2026, Spanish campaign, including the CMOS cameras and the tracking mounts. We are also grateful to our friend and colleague Prof. Daniele Bellio for allowing the use of his Baker-Schmidt telescope for the observing campaign in Spain. During the preparation of this manuscript/study, the authors used ChatGPT 6 to correct English. The authors have reviewed and edited the output and take full responsibility for the content of this publication.
\end{acknowledgments}






\bibliographystyle{aasjournalv7}
\bibliography{Vulcanoids_references}

\end{document}